\documentclass[5p]{elsarticle}
\usepackage{lineno,natbib}
\modulolinenumbers[5]

\journal{Solid State Ionics}

\usepackage[T1]{fontenc} 
\usepackage[utf8]{inputenc}
\usepackage{newtxtext}
\usepackage{newtxmath}
\usepackage{graphicx}
\usepackage{siunitx} 
\usepackage[version=4]{mhchem}
\usepackage{booktabs}
\usepackage[english]{babel}
\usepackage{csquotes}
\usepackage[unicode,colorlinks=true,allcolors=blue]{hyperref}
\usepackage{cleveref}
\usepackage{microtype}

\newcommand{\bnmr}{$\beta$-NMR}

\newcommand{\slr}{SLR}

\newcommand{\eli}{\textsuperscript{8}{Li}}

\newcommand{\elip}{\textsuperscript{8}{Li}\textsuperscript{+}}
\newcommand{\elin}{\textsuperscript{8}{Li}\textsuperscript{0}}
\newcommand{\lip}{{Li}\textsuperscript{+}}

\begin{document}

\begin{frontmatter}

\title{Properties of Ultradilute \lip\ in Glassy Quartz from beta-detected NMR}

\author[ubcchem,ubcqmi,triumf]{W.A. MacFarlane\corref{cor1}}
\ead{wam@chem.ubc.ca}
\cortext[cor1]{Corresponding author}

\author[ubcchem]{V.L. Karner}
\author[ubcchem]{S.L. Spencer}
\author[ubcsci]{J.O. Ticknor}
\author[triumf]{R.M.L. McFadden}
\author[cmms,sfu,waterloo]{I. McKenzie}
\author[cmms]{G.D. Morris}
\author[cmms,sfup]{S.R. Dunsiger}
\author[uvic]{T. Junginger}
\author[triumf]{A. Lennarz}

\address[ubcchem]{Chemistry Department, University of British Columbia, 2036 Main Mall, Vancouver, BC V6T 1Z1, Canada}
\address[ubcqmi]{Stewart Blusson Quantum Matter Institute, University of British Columbia, Vancouver, BC V6T~1Z4, Canada}
\address[ubcsci]{Faculty of Science, University of British Columbia, 2207 Main Mall, Vancouver, BC V6T 1Z4, Canada}
\address[cmms]{Centre for Molecular and Materials Science, TRIUMF, 4004 Wesbrook Mall, Vancouver, BC V6T 2A3, Canada}
\address[sfu]{Department of Chemistry, Simon Fraser University, 8888 University Drive, Burnaby, BC V5A 1S6, Canada}
\address[sfup]{Department of Physics, Simon Fraser University, 8888 University Drive, Burnaby, BC V5A 1S6, Canada}
\address[waterloo]{Department of Physics and Astronomy, University of Waterloo, 200 University Avenue West, Waterloo, ON N2L 3G1, Canada}
\address[uvic]{Department of Physics and Astronomy, University of Victoria, 3800 Finnerty Road, Victoria, BC V8P 5C2, Canada}
\address[triumf]{TRIUMF, 4004 Wesbrook Mall, Vancouver, BC V6T 2A3, Canada}

\begin{abstract}
We report new measurements of implanted \elip\ \bnmr\ in high purity vitreous \ce{SiO2} and make a detailed comparison to
crystalline $\alpha$-quartz\cite{quartz2025}.
The NMR lines are wide, consistent with quadrupolar broadening by a quadrupolar interaction quantitatively similar to the crystal.
Like the crystal, slow dynamics of the resonance condition alter the lineshape through spectral diffusion during the resonance measurements.
The spin-lattice relaxation is biexponential (rather than stretched), similar to the crystal.
The two $1/T_1$ rates are similar in magnitude to the crystal, but with different temperature dependence.
Features around $150$ K which in the crystal were attributed to the formation of \elin\ are absent in the glass.
The broad diffusive peak in the large slow component is shifted up in temperature,
indicating diffusion is {\it slower} in the glass.
At $\sim 30$ K, below where the relaxation in the crystal has frozen out,
the glass shows another broad low temperature peak in the rate indicating
relaxation by low energy excitations absent in the crystal.
\end{abstract}


\end{frontmatter}


\section{Introduction}

Using beams of hyperpolarized short-lived $\beta$-radioactive \elip, we have undertaken a study the diffusivity of ultradilute \lip\
in a variety of solid hosts via beta-detected NMR (\bnmr)\cite{AHS1983,ZPCRev2022}.
The NMR properties are ``read out'' via the anisotropy of the (weak) beta decay which
correlates the direction of the high energy emitted beta with the nuclear spin at the instant of decay.
Very different from thermodynamic ionic intercalation, implantation reveals the fully {\it isolated} probe ion,
a situation that is hard to obtain otherwise, but one that is, by virtue of its simplicity, most amenable to detailed microscopic modeling.
A particularly interesting case is that of one dimensional (1D) diffusion, with the
prominent example rutile \ce{TiO2}\cite{McFadden2017,Spencer2026} where we also used an independent radiotracer method to study the \lip\ mobility\cite{Chatzichristos2019}.
NMR is a microscopic probe of diffusion via fluctuations of the local nuclear spin Hamiltonian, caused by stochastic motion of the ion.
This can be quite independent of bulk transport properties such as ionic conductivity, particularly in 1D,
where crystal defects can easily block channels limiting long range diffusion.
In contrast, the radiotracer method reveals diffusion on the scale of the implantation depth\cite{Chatzichristos2019}, providing a complementary picture.

Recently, we turned our attention to crystalline quartz\cite{quartz2025}.
Like rutile, the $\alpha$-quartz structure contains one dimensional channels large enough for diffusion of small interstitials, but its
channels are {\it chiral}, threading through the spiralling array of corner-linked \ce{SiO4} tetrahedra of $\alpha$-\ce{SiO2}.
In addition to evidence of diffusion below 300 K, we found surprising behavior at lower temperature and suggested it might reflect
formation of the neutral \elin, possibly mediated by the common impurity hydrogen\cite{quartz2025}.
To shed some light on this possibility and to probe diffusive relaxation in a glassy counterpart, we report here \elip\ \bnmr\
in two samples of high purity\footnote{The hydrogen content of the glass studied here is less than 5 ppm, in contrast to the crystal where it is on the order of 2000 ppm.} glassy quartz.

Vitreous \ce{SiO2} is an extremely important and well studied network glass.
Typically, it is nearly 20\% less dense than the crystal (2.2 vs.\ 2.65 g/cm$^3$)
indicating significant free volume. One way this manifests microscopically
is in larger connected rings of \ce{SiO4} tetrahedra\cite{Rino1993,Elliott1991,Uchino2005}.
It is also a ``strong'' glass former, with Arrhenius viscosity in the liquid state
above its glass transition $T_g \sim 1500$ K\cite{Micoulaut2016}.
Here, we study two high purity samples with particularly low hydrogen content
to test the suggestion that hydrogen reacts with interstitial \lip\ in \ce{SiO2} at low temperature to form \elin.

In brief, the complex temperature dependence found in the crystal around 150 K, that may be due to \elin, is absent in the glasses.
This may be a consequence of the amorphous structure rather than the absence of hydrogen.
Aside from this, the data show remarkable similarities with the crystal in both resonances and relaxation.
The resonances appear quadrupolar broadened with a quadrupolar interaction remarkably similar to the crystal.
The spin-lattice relaxation is biexponential rather than stretched, and the rates
show \elip\ is substantially {\it less} mobile in the glass compared to the crystal, and that the glass
possesses very low energy vibrational excitations absent in the crystal.

\section{Experiment}

Two samples of vitreous silica of dimensions $8 \times 10 \times 1$ mm were obtained:
a low hydrogen ($\le 1$ ppm) Hereaus Suprasil 300 substrate from UQG Optics (Cambridge, UK) and
a second sample of GE 124 quartz from Electron Microscopy Sciences (Hatfield, USA).
Both were optically polished (roughness $<  100$ nm), but the EMS substrate was extremely smooth ($<  1$ nm).
The $c$-cut $\alpha$-\ce{SiO2} quartz crystal from \cite{quartz2025} was also used as a comparison.
X-ray diffraction characterization is included in the Appendix.
The samples were sonicated to clean their surfaces prior to mounting in the ultrahigh vacuum UHV ($\sim 10^{-10}$ Torr) coldfinger cryostat centred in the bore of a horizontal superconducting solenoid providing a highly homogeneous experimental magnetic field $B_0 = 6.55$ T perpendicular to the surface of the sample.

The measurements were performed using the ISAC radioactive ion beam facility at TRIUMF (Vancouver, Canada) with a beam of
short-lived \elip\ with intensity $\sim 10^7$ ions per second.
The \eli\ were spin-polarized in flight using collinear optical pumping in the polarizer segment of the beamline.
The hyperpolarized\footnote{With polarization $\sim 70$\%, the nuclear spins are predominantly in the extremal $|m|=2$ states.}
ions were then focused into a beamspot $\sim 2$ mm in diameter, with energy $24.84$ keV,
centred on the sample. At this energy, SRIM\cite{Ziegler2010}
simulations predict a mean implantation depth of $195$ nm into \ce{SiO2} glass.

Following implantation, the \eli\ nuclear spin ($I=2$) polarization
\[
p_z = \langle I_z \rangle/I
\]
was monitored via the $\beta$-decay asymmetry using two
fast plastic scintillation counters down- ($F$) and up- ($B$) stream of the sample. The two counter asymmetry is
\[
\mathcal{A} = \frac{F-B}{F+B} = k p_z,
\]
where $k \sim 0.1$ is determined by the intrinsic asymmetry of the \eli\ $\beta$-decay ($0.33$), as well as the instrument and $B_0$.
The polarization direction (helicity) was alternated by switching the sense of circular polarization of the pumping laser.
Measurements were made separately in each helicity. $\mathcal{A}_\pm$, the asymmetry for the two helicities are then
differenced to form the combined asymmetry to maximize statistics and minimize systematics.

Three types of measurements were made: spin-lattice relaxation, resonance and RF comb resonance. The first is the simplest, since the
hyperpolarized \eli\ is implanted with $p_z$ far from equilibrium, to observe the relaxation, the incident beam is pulsed.
Typically a pulse length $\Delta=4$ s (several \eli\ lifetimes $\tau = 1.21$ s) is used. Shorter pulses result in a slower accumulation of statistics,
and the gain in statistics is not very substantial for longer pulses. The detector counts are histogrammed as a function of time with a 10 ms resolution.
The time-resolved $\mathcal{A}(t)$ is then constructed from the detector histograms. During the pulse, the relaxation approaches a dynamic equilibrium
given by the balance between the arrival of new polarization and its decay through spin-lattice relaxation processes, the rate $1/T_1$ of NMR.
No RF is used for these measurements, and the result is the average relaxation of all the \eli\ in the sample.
After the pulse, the  remaining polarization  relaxes towards its thermal equilibrium value, very near zero on the scale of the initial hyperpolarization.
The discontinuity in implantation rate at time $t=\Delta$ produces a pronounced kink in the time dependence $\mathcal{A}(t)$.
This characteristic relaxation function for pulsed beam \bnmr\ is fit over the full time range by convoluting
the relaxation function with the square beam pulse.

For resonances, the beam is continuously implanted and a continuous wave harmonic transverse RF magnetic field $B_1$ is applied at a specific frequency near the NMR frequency $\nu_0$. With the gyromagnetic ratio of \eli, $\gamma/2\pi = 6.30198$ MHz/T,
in the external field $B_0 = 6.55$ T, $\nu_0 \approx 41.27$ MHz.
At each applied frequency, $\mathcal{A}(\nu)$ is averaged for a measurement time (1 s) before the frequency is stepped.
The frequency scan is then repeated alternating frequency step direction and helicity.

Because \eli\ is a quadrupolar nucleus with a small nuclear electric quadrupole moment $Q = +32.6 $ mb\cite{Voss2011}, its spin is
also coupled to the electric field gradient (EFG), $eq$ at its implantation site in a solid. This coupling
is typically weaker than the Zeeman interaction with $B_0$ but larger than the other couplings between the nucleus and its the atomic environment.
Its scale is conventionally\cite{CohenReif1957} given as the quadrupole frequency which, for $I=2$, is
\begin{equation}
\nu_Q = \frac{e^2qQ}{4h} = \frac{C_q}{4},
\label{eq:nuq}
\end{equation}
where $C_q$ is the conventional quadrupole coupling constant.
A specific EFG splits the resonance from a single line into a set of $2I = 4$ quadrupole satellites.
When $\nu_Q \ll \nu_0$ which is often the case in Tesla fields for \eli, the quadrupolar interaction can be treated as a first order
perturbation on the Zeeman interaction. In this limit, the splittings ($|\Delta m| = 1$ transitions) for $I=2$ are given by,
\begin{equation}
\nu_i = \nu_0 + n_i \frac{\nu_Q}{4} \left( 3 \cos^2 \theta - 1 + \eta \sin^2 \theta \cos 2\phi \right),
\label{eq:splittings}
\end{equation}
where $n_i = \pm 1 (\pm 3)$ for the inner(outer) satellites; $\eta \in [0,1]$ is the dimensionless asymmetry parameter of the
EFG; and $\theta$ and $\phi$ are the polar and azimuthal angles of $B_0$ in the principal axis coordinate system of the EFG,
which is a second rank tensor with largest principal component $V_{ZZ} = eq$.

The motivation for the RF comb excitation is to address all the quadrupolar satellites simultaneously,
substantially enhancing the resonance signal from any well-defined quadrupole split pattern\cite{IttermannPRB1999,Minamisono1993}.
This is accomplished by first finding the centre of the resonance using a single RF frequency resonance as discussed above.
With the central frequency $\nu$ set, a comb excitation, i.e.\ the sum of 4 equal amplitude harmonic frequencies at $\nu \pm x, \nu \pm 3x$ is sent to the (nonresonant) NMR coil.
The splitting of this pattern (parametrized by $x$) is scanned over a range. A large resonance will arise when $x$ matches the condition of \Cref{eq:splittings}, but there will also be smaller alias lines at $x = 3 \nu_Q$ and $\nu_Q/3$ when two lines of the comb overlap two of the satellites.
In a glass, randomness in the local environment due to structural disorder is expected to give rise to a distribution of EFGs (both magnitude and orientation) and
thus a distribution of quadrupole splittings.

The uncertainties (error bars in $\mathcal{A}$ in the figures) are purely statistical from the Poissonian detector counts\footnote{Runs have typically have total integrated counts on the order of $10^9$}. The data,
both resonances and relaxation, were analyzed using homemade codes using MINUIT\cite{MINUIT1975} from CERN's ROOT framework\cite{Root1997} which uses these uncertainties in non-linear least squares fitting.

\section{Results}

\begin{figure}[th]
\begin{center}
\includegraphics[width=\columnwidth]{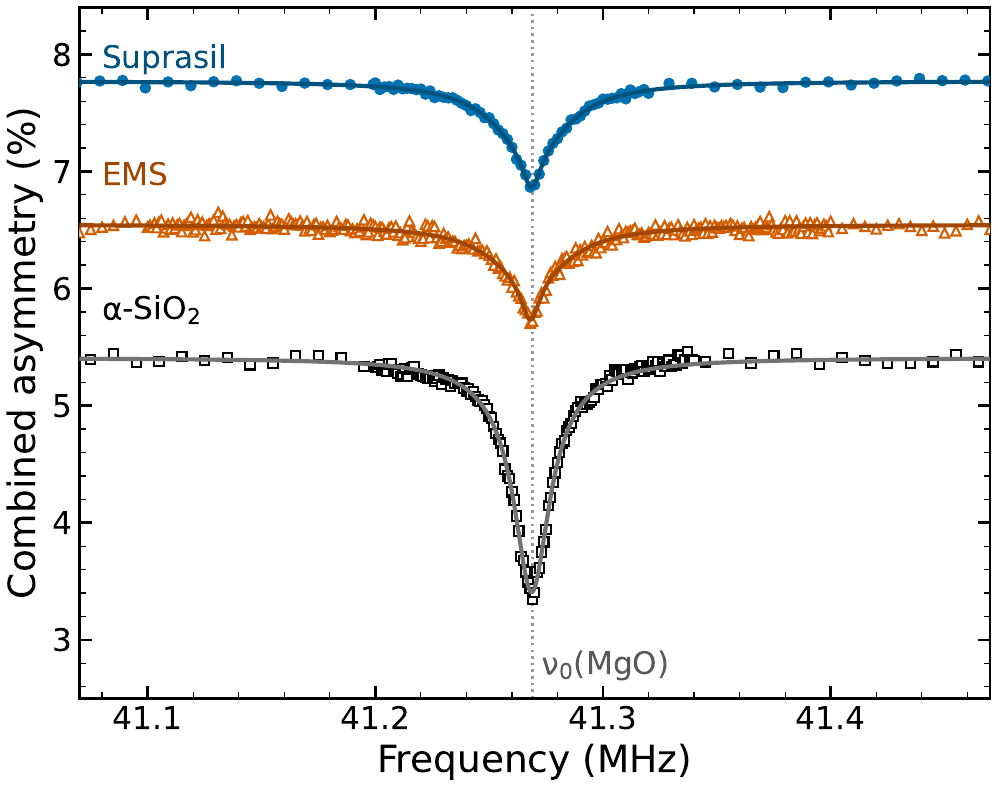}
\caption{
\bnmr\ spectra of the two quartz glass samples at $B_0=6.55$ T and $T=300$ K compared to crystalline $\alpha$-SiO$_2$\cite{quartz2025}.
Fits to a biLorentzian are shown as the curves. The vertical dotted line marks the position of the resonance in cubic MgO
which serves as the frequency reference ($\nu_{\mathrm{MgO}} = 41.2689373(15)$ MHz). The data are vertically offset for clarity.
}
\label{fig:spectra}
\end{center}
\end{figure}

\Cref{fig:spectra} shows the \eli\ NMR spectra at 300 K for the two vitreous silica samples as well as the crystal.
The resonances are quite similar, showing no qualitative distinction between the crystal and its glassy counterparts.
As was already noted in \cite{quartz2025}, the resonance in the crystal shows no quadrupolar splitting.
Local disorder in the glasses should produce a strongly quadrupolar broadened lineshape.
The spectra fit well to a biLorentzian (the sum of two Lorentzians with shared central frequency)
that captures the sharp central component.
From the fits, the line widths differ systematically at the level of 10\%, see \Cref{tab:resparms}.
While there is no resolved splitting, unlike the glasses the crystal shows a small difference in the resonance position between the two helicities (not shown). This splitting is small compared to the linewidth, so that it is not apparent in the combined spectrum.
Stronger evidence for a well-defined splitting is found in the comb spectra (see below).
The line is narrowest in the crystal, partially accounting for its substantially larger amplitude.

To determine the resonance shift, we performed a separate calibration of the field using cubic MgO with its narrow \elip\ NMR.
The position of the MgO resonance is shown as the vertical dotted line in \Cref{fig:spectra}, clearly indicating that the shifts in
\ce{SiO2} are small. To quantify them, we used the fits to compute the relative shift (ppm) as
\[
K = \frac{\nu_{\mathrm{res}} - \nu_{\mathrm{MgO}}}{\nu_{\mathrm{MgO}}} \times 10^6,
\]
with the results at 300 K of about $-9$ ppm for both glasses. One contribution to the shift
is from the bulk (diamagnetic) susceptibility of \ce{SiO2}\cite{Marshall1969}. Using an approximate
demagnetization factor based on the shape of the samples ($N=0.79$\cite{Aharoni1998}) demagnetization has reduced the negative shift by about 5 ppm,
so the corrected value is $K = -13(3)$ ppm. Because \ce{Li} has a very small range of chemical shifts, we do not
expect $K$ will give us much information, in contrast to other NMR nuclei\cite{Stebbins1987,Trease2017}.

\begin{figure}[th]
\begin{center}
\includegraphics[width=\columnwidth]{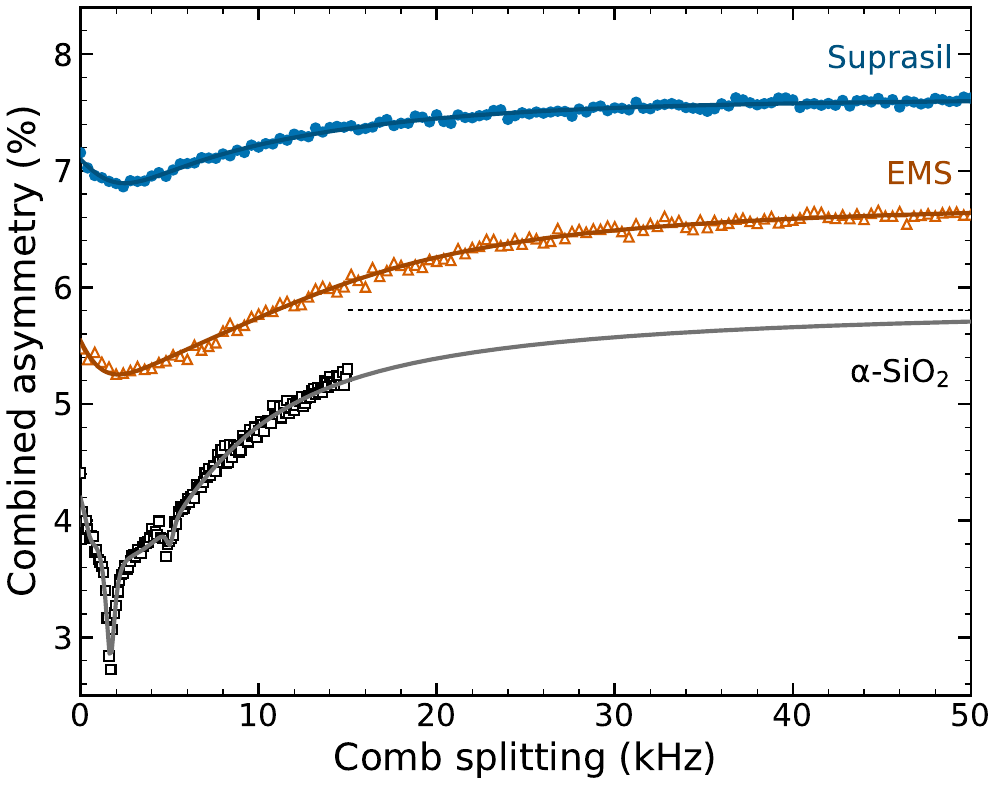}
\caption{
\bnmr\ comb spectra of the two quartz glass samples at $B_0=6.55$ T and $T=300$ K compared to crystalline $\alpha$-SiO$_2$\cite{quartz2025}.
The comb excitation is centred on the resonance positions found in \Cref{fig:spectra}, and the horizontal axis is the comb splitting parameter (see text). The broad resonances are fit with an asymmetric Lorentzian, and (for the crystal) additional sharp Lorentzian resonances when the comb matches the 4 quadrupole satellites and an alias at $3\times$ this frequency where the inner comb lines match the outer quadrupole satellites.
The horizontal dotted line indicates the off-resonance baseline asymmetry for the narrow scan in the crystal.
The data are vertically offset for clarity.
}
\label{fig:comb}
\end{center}
\end{figure}

\begin{table}[tbh]
\centering
\caption{Resonance parameters at $B_0=\SI{6.55}{T}$ and $T=\SI{300}{K}$.
The FWHM is that of the resonances in \Cref{fig:spectra}; the comb peak and width
are for the broad component of the comb spectra in \Cref{fig:comb}.}
\label{tab:resparms}
\begin{tabular}{l S[table-format=2.1] S[table-format=1.1] S[table-format=1.1]}
\toprule
Sample & {FWHM} & {Comb peak} & {Comb width} \\
       & {(kHz)} & {(kHz)}    & {(kHz)}      \\
\midrule
EMS                & 22.4 & 2.1 & 9.9 \\
Suprasil           & 25.3 & 2.5 & 8.7 \\
$\alpha$-\ce{SiO2} & 20.2 & 2.9 & {${\sim}8$} \\
\bottomrule
\end{tabular}
\end{table}

Centred on the unsplit resonances in \Cref{fig:spectra}, comb spectra at 300 K are shown as a function of
comb splitting parameter in \Cref{fig:comb}. Here the crystal shows direct evidence of quadrupole splitting
in the sharp resonance at about 1.7 kHz with its $3\times$ alias also visible.
From density functional theory supercell calculations of the EFG
at the predicted crystallographic (Wyckoff $3a$) interstitial site,
this peak should occur at 5.3 kHz\cite{quartz2025}.
In both glasses as well as the crystal there is a broad resonance
centred at small (but nonzero) comb splitting, see \Cref{tab:resparms}.
This suggests a broad distribution of quadrupole splittings with a similar average in each case which is also
comparable to the sharp crystal site EFG. While there is very little range of comb splittings below the peak position, the broad lines appear
asymmetric, so we fit them with an asymmetric Lorentzian\cite{Stancik2008}, giving the curves shown in \Cref{fig:comb}.
The high frequency halfwidths of the broad peaks (a measure of the breadth of the distribution of quadrupole splittings),
see \Cref{tab:resparms}, are substantially larger than the average values from the peak positions.

\begin{figure}[th]
\begin{center}
\includegraphics[width=\columnwidth]{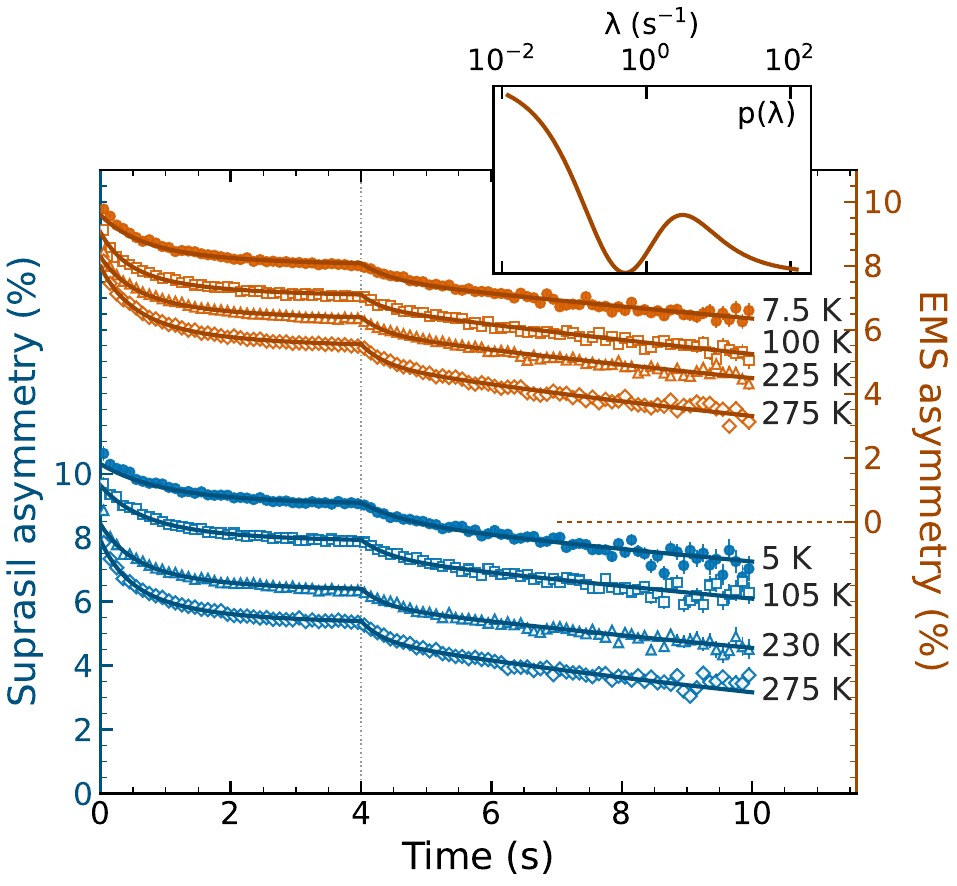}
\caption{
A subset of the spin-lattice relaxation data (binned by a factor of 10) for the two glasses. The dotted vertical line marks the end of the beam pulse. The similarity of the data between the two samples is evident. The curves are the biexponential fits. The inset shows a regularized inverse Laplace transform (see text) demonstrating the two component character.
}
\label{fig:slrdata}
\end{center}
\end{figure}

Examples of the time-dependent spin relaxation data are shown in \Cref{fig:slrdata}. As with the resonances, the two glassy
samples are quite similar.
The relaxing $\mathcal{A}(t)$ show some characteristic features: there is a small fast-relaxing component most apparent as
the curvature near $t=0$ as well as a larger slow-relaxing part evident as the late time slope.
Dynamic heterogeneity in glasses often results in a stretched
exponential spin relaxation\cite{emim2019,McKenzie2018,Heitjans1991,Heitjans1998}, but this heuristic does not work well in \ce{SiO2}.
Stretched fits are significantly worse, and the required stretching exponent is very small ($\sim 0.2$).
To demonstrate this, we calculated the (Tikhonov regularized) inverse Laplace transform, the distribution
of relaxation rates $p(\lambda)$), using the highest statistics data (EMS, 225 K, $\sim 1.55\times10^9$ counts) and
regularization parameter $\alpha = 6\times10^3$\cite{ILT2023}. As shown in the inset of
\Cref{fig:slrdata}, $p(\lambda)$ shows two clear peaks, one at low and one at intermediate $\lambda$.
In contrast, for a stretched exponential, $p(\lambda)$ (the Kohlrauch Williams Watts distribution) is very broad but shows only a single peak\cite{LP1980}.
Based on this, we fit the data to a biexponential where the spin polarization at time $t'$ after implantation follows,
\begin{equation}
p_z(t') = (1-f_{f})e^{-\lambda_{s}t'}+f_{f}e^{-\lambda_{f}t'},
\label{eqn:biexp}
\end{equation}
with about a factor of 20 between the two \slr\ rates $\lambda_i \equiv (1/T_1)_i$ where $i=s,f$ for the slow and fast relaxing components and
$f_f \in (0,1)$ is the relative fraction of the fast component. The $\mathcal{A}(t)$ at each temperature
was fit to this function convoluted with the square beam pulse.
The main difficulty with the biexponential is overparametrization.
Remarkably, the relaxation in the crystal is also biexponential\cite{quartz2025} affording the opportunity
of a detailed comparison. This also indicates this form of the relaxation function is unrelated to
the degree of crystalline order.
Another feature of the data, distinct from the crystal, is evident in \Cref{fig:slrdata}:
the amplitude $\mathcal{A}(t=0)$ grows as the temperature is lowered, i.e.\
the relaxation data in \Cref{fig:slrdata} are not artificially offset as a function of $T$.
In contrast, $\mathcal{A}(0)$ for the crystal at high field is constant with $T$.
To minimize the number of free parameters, the data were fit globally with the
amplitude constrained to lie on a smooth curve increasing towards $T=0$.
The fast component fraction $f_f$ was allowed to vary.
$f_f(T)$ (see Appendix) differs significantly from the crystal; specifically,
at 300K, it is comparable at $\sim40$\%, but it then falls smoothly until about 200 K,
below which it is quite constant at $\sim20$\% for both glass samples.
Importantly, it shows none of the complex $T$ dependence seen in the crystal between 100 and 200 K\cite{quartz2025}.
The resulting fits give a good account of the data [reduced $\chi^2=(1.01,0.97)$ on $(27145, 31936)$ degrees of freedom for (EMS, Suprasil)]
with examples shown as the curves in \Cref{fig:slrdata}.

\begin{figure}[th]
\begin{center}
\includegraphics[width=\columnwidth]{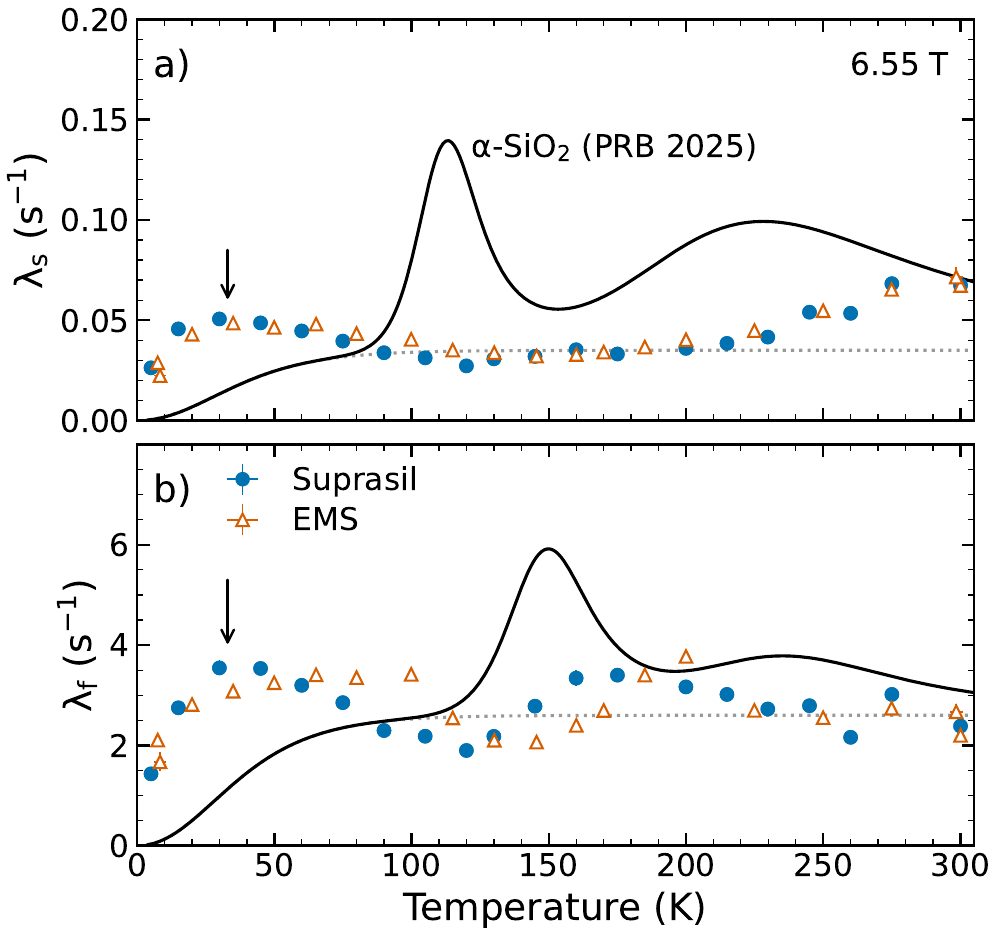}
\caption{
The biexponential a) slow  and b) fast relaxation rates in comparison to crystalline $\alpha$-SiO$_2$(black curves).
a) The diffusive peak at about 220 K may have shifted up to 300 K in the glass. The sharp peak is absent.
b) The fast rate is also comparable to the crystal, with some differences between the two glasses.
The vertical arrows indicate the weak broad low temperature peak seen in both rates.
The black curves are fits to the corresponding data in the crystal\cite{quartz2025} with background (nondiffusive)
rates shown as the dotted horizontal lines.
}
\label{fig:slrrates}
\end{center}
\end{figure}

The relaxation rates from the biexponential fits are shown in \Cref{fig:slrrates} together with the smooth curve from the
analysis of the quartz crystal\cite{quartz2025}. Both rates are in the same range as those from the crystal,
but they show very different temperature dependence. For example, the prominent narrow peak in $\lambda_s$ is absent, and the broad diffusive peak appears shifted up in temperature. The sharp peak in $\lambda_f$ is similarly absent, though the broad peak may have shifted downwards.
Both rates have broad low temperature peaks below where the relaxation freezes out in the crystal (vertical arrows).

Finally, we observed that the suprasil exhibited some low temperature (5 K) ionoluminescence, though it was much weaker than in the crystal,
confirming that neither hydrogen nor crystallinity are essential to this phenomenon.

\section{Discussion}

Recalling our original motivation, the SLR data in vitreous quartz shows
clear characteristic differences with the crystal\cite{quartz2025}.
Though the (large component) slow relaxation rate in \Cref{fig:slrrates}a) is on the same order, $\lambda_s(T)$,
which is very similar in both glasses,
shows very different features: the absence of the sharp peak ($\sim 110$ K).
The broad diffusive peak ($\sim 225$ K in the crystal) seems to have been shifted up to at least 300 K,
but higher temperature data would be required to confirm this.
It is not clear whether this difference is related to the H content or
the lack of crystallinity. To make a firm conclusion about the role of H,
we would need to study a crystal with substantially reduced \ce{OH} content (not hydrothermally grown).

However, the current data permits a detailed comparison between the behavior of ultradilute \elip\
implanted into typical vitreous \ce{SiO2} and its crystalline form $\alpha$-quartz.
NMR studies of microscopic \lip\ diffusion typically show higher mobility in the glass\cite{Bishop1968,Qi2005}.
Here we find the opposite: the diffusive relaxation peak in $\lambda_s(T)$ is either
absent or substantially shifted up in temperature.
Note the position of the peak in $\lambda$ robustly coincides with $\omega_0\tau \approx 1$,
where $\tau$ is the correlation time of the elementary diffusive hopping process.
This discrepancy is probably not a special feature of \ce{SiO2} but rather a consequence of the
dilute limit. In the other studies\cite{Bishop1968,Qi2005}, \lip\ is present at very high concentration, since the
crystalline version represents a stoichiometric \ce{Li} compound. In this case, the \lip\ sites
(in either the glass or crystal) are highly occupied, and \lip\ mobility
will be strongly influenced by Coulomb repulsion.
By contrast, the implanted \elip\ is only ever at trace concentrations ($< 0.6$ ppb), and \ce{Li-Li}
interactions can be completely neglected.

Next we give a detailed comparison with the crystal.

\paragraph{Resonance Lineshape}

In the amorphous \ce{SiO2}, variations in the local electric environment of the implanted \elip\ make the EFG microscopically heterogeneous, giving rise to a broad distribution of quadrupolar splittings (\Cref{eq:splittings}) and a quadrupolar broadened line without resolved features.
The lines in the glass are thus not surprising, but the similarity with the crystal is unexpected\footnote{In all cases,
the resonance is representative primarily of the larger slow relaxing signal.
The difference in fraction is enhanced by the difference in the rates which reduces the time average asymmetry of the fast component further.}.
Slow fluctuations of the resonance condition over the 1 second integration time alters the lineshape in the crystal,
making it broad and featureless. This ``spectral diffusion'' is confirmed by hole-burning measurements\cite{quartz2025}
where an RF field centred on the line has both rapid (static) and slow (mediated by spectral diffusion) effects on the asymmetry.
A brief hole-burning measurement on the EMS sample (not shown) at 300 K shows a similar effect in the glass.
The spectral diffusion is found to occur on a timescale $\sim 100$ ms, much too long to contribute to spin-lattice relaxation.
However, spectral dynamics on this timescale are reflected in other NMR measurements\cite{Wilkening2008}.
In the crystal, amplification of well-defined quadrupole splittings by the comb excitation is sufficient to bring it out of the broad line.
(sharp comb resonance in \Cref{fig:comb}). Hopping among the $3a$ sites in a channel with $B_0 \parallel c$ does not alter the quadrupole splitting, so the lowest barrier diffusive dynamics does not cause a broadening and cannot explain the broad line in the crystal.
There must be additional EFG contributions, possibly from nearby disorder to broaden the resonance.
In contrast, in the glass slow dynamics among sites (which are generally inequivalent)
can provide both the broadening and spectral diffusion required.

\begin{figure}[th]
\begin{center}
\includegraphics[width=0.5\columnwidth]{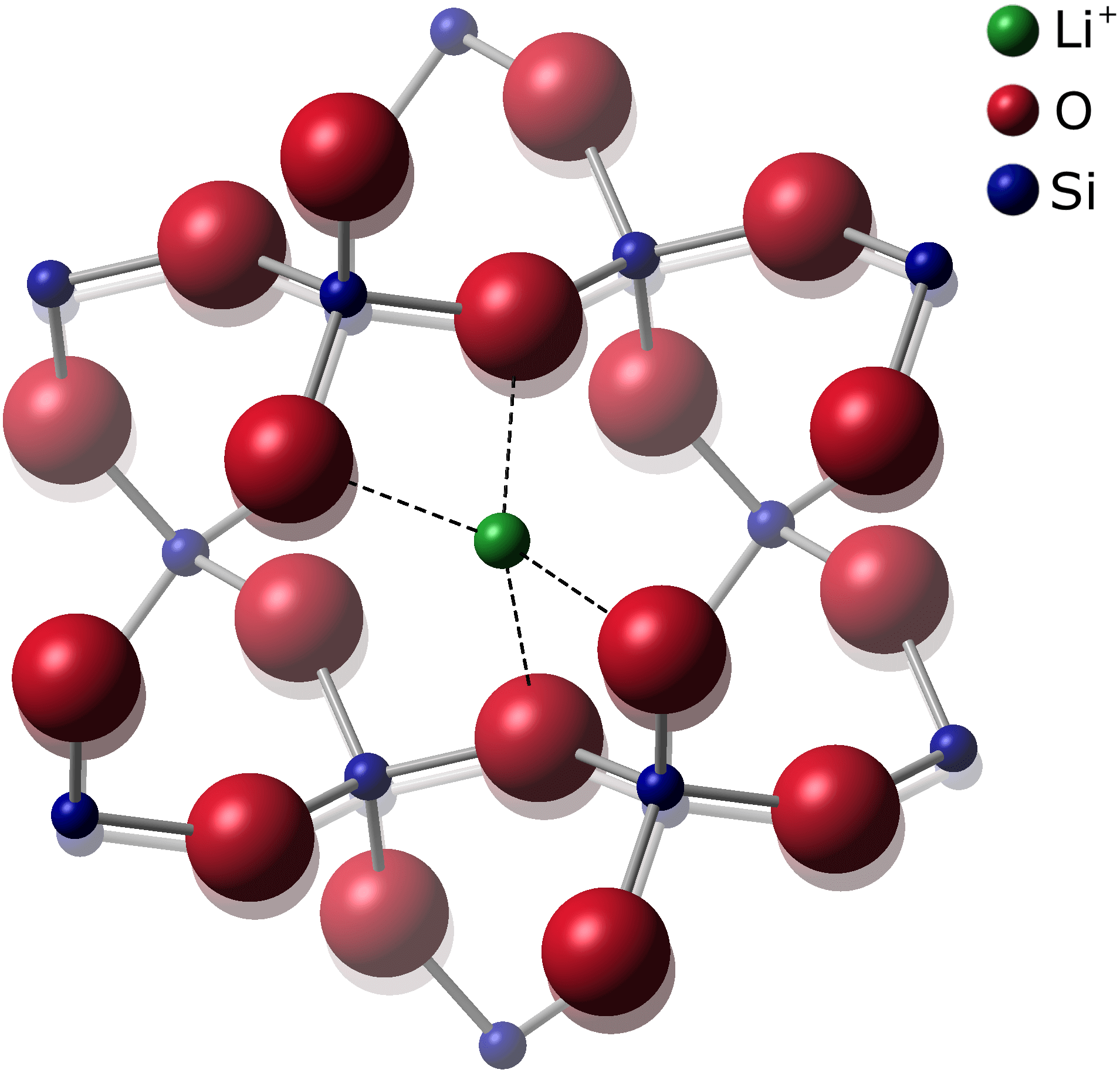}
\caption{
The quasi-tetrahderal $3a$ interstitial site for the implanted \ce{Li} (green) in the quartz crystal structure viewed along the $c$ axis.
The Li is surrounded by a ring of interconnected \ce{SiO4} units. The computed electric field gradient at the site is small ($\nu_Q= -29$ kHz), but the experiment finds an even smaller value\cite{quartz2025}. With the substantially lower density of the glass, the similarity of $\nu_Q$
from \Cref{fig:comb} is unexpected.
}
\label{fig:site}
\end{center}
\end{figure}

Assuming the dominant source of broadening is quadrupolar, the widths give some measure of the size of $\nu_Q$.
Hyperpolarization of \elip, produces a different intensity pattern for the quadrupole satellites than conventional NMR\cite{BiPol2014}:
the outer satellites are largest. With its integer spin, the spectrum also shows no central transition. This favours a quadrupolar width
on the scale of the outer satellite splittings (\Cref{eq:splittings} with $n_i = \pm3$).
This is consistent with the $\sim 3$ fold narrower comb spectra (\Cref{fig:comb} compared to \Cref{fig:spectra}).
From this, the width of the distribution of $\nu_Q$ in the glass is on the order of $10$ kHz
with a small (but finite) average shown by the non-zero comb resonance position.
The average value in the glasses is comparable to the sharp line from the $3a$ site in the crystal shown in \Cref{fig:site}.
In \ce{SiO2}, $\nu_Q$ for \elip\ is considerably smaller\footnote{ One can compare $^7$Li and \eli\ quadrupole interactions,
since their quadrupole moments are quite similar, $^8Q/^7Q = 0.81$\cite{Voss2011}.}
than in lithium silicate glasses\cite{Voigt2005}.
The much larger EFG in lithium silicate is likely due to the high concentration of charged \lip,
while the small value in quartz reflects the substantial covalence of the Si-O bond.

The similarity in the average $\nu_Q$ between the glasses and the crystal as given by the
comb resonance position in \Cref{fig:comb} and \Cref{tab:resparms} is unexpected.
The free volume in the glass should yield some sites in larger interstices having a smaller EFG, skewing the EFG distribution to smaller values.
The data say otherwise. If such interstices exist, the implanted \elip\ may not occupy them uniformly.
Instead, it may bind to the surrounding silica in sites not too different than the quasi-tetrahedral $3a$.
The distribution of EFGs might be accessible computationally by adapting extensively
developed molecular dynamics simulations (e.g. for lithium silicates \cite{Lammert2003,Habasaki2004}) to the dilute limit,
and then feeding various local environments into a density functional code to estimate the EFG\cite{quartz2025}.

\paragraph{Relaxation Function}

The spin-lattice relaxation function (NMR recovery curve) is biexponential and very similar to the crystal.
Microscopic hetereogeneity in glasses usually gives rise to stretched exponential relaxation reflecting a broad distribution of local
rates\cite{Stockmann1984,Uemura1985}. For example, this is found via \eli\ \bnmr\ in lithium silicate
glasses\cite{Heitjans1982}\footnote{This type of \bnmr\ experiment is done using polarized neutron activation,
so it is essential that the material studied contains macroscopic amounts of the precursor $^7$Li.}.
Interestingly, conductivity relaxation in sodium silicate glasses evolves toward a single exponential in the dilute limit\cite{Patel1992}.
Stretching in this macroscopic quantity appears to be related to interaction among the alkali cations.
But with ultradilute implanted \elip, we routinely find stretched exponentials in polymer\cite{McKenzie2018}
and molecular\cite{emim2019} glasses, so this cannot be a generic feature of the diulte limit.
In \ce{SiO2}, the dynamics of the glass is largely frozen out deep in the glassy state ($T<T_g/5$), but the distribution of
static environments should still yield inhomogeneity in the local \eli\ relaxation.

What does the biexponential mean? The relaxation function of an $I=2$ nucleus results from transitions among
its nuclear magnetic sublevels towards their equibilbrium populations.
If these transitions originate in slow fluctuations of the quadrupole interaction, the resulting relaxation is
intrinsically biexponential\cite{Becker1982}, but the fast component in our data is much too large to be consistent with this theory.
Another mechanism for biexponential recovery is coupling to a second (hetero) nuclear spin with its own relaxation.
In this case, the Solomon equations\cite{Solomon1955} give rise to a biexponential.
The only viable candidate is the 4.7\% abundant $^{29}$Si.
Coupling between $^7$Li and $^{29}$Si has even been measured in lithium silicate glasses\cite{Voigt2005}.
But at 6.55 T, the frequencies of \eli\ and $^{29}$Si differ by more than 10 MHz, effectively decoupling their relaxation.

Since it doesn't appear intrinsic to the relaxation of \eli, the two components in \Cref{eqn:biexp} imply two distinct populations of implanted \elip\ with very different relaxation properties. For simplicity, we refer to these as two ``sites''. It is interesting to note that at 300 K, both these glass samples (as well as another reported in \cite{quartz2025}) all converge on a very similar relaxation function which is also very similar to the crystal. The main distinction with the glasses is at low temperature where the fast component is less than half as large as the crystal (see Appendix). This suggests a bottleneck in the glasses limiting formation of the fast relaxing site, likely this has to do with diffusion (\lip\ or another species, e.g.\ a liberated H atom).

\paragraph{Relaxation Rates}

The large amplitude slow-relaxing signal has a rate comparable to the ``background'' $\lambda$ identified in Ref.\ \cite{quartz2025},
see the dotted line in \Cref{fig:slrrates}a). It has a similar temperature dependence, but it freezes out at a lower temperature in the crystal.
Closer examination suggests a broad maximum near 30 K (vertical arrows in \Cref{fig:slrrates}).
This is reminiscent of the low temperature relaxation in the lithium alumino-silicate spodumene\cite{Qi2005},
where it was ascribed to a local motion (distinct from long range diffusion).
The broad plateau above this is also similar to some lithium silicate glasses\cite{Gobel1979}.
However, below about 20\% Li, these glasses are unstable to phase separation\cite{Maekawa1991}, and neither approaches the dilute \ce{Li} limit.
The slow relaxation is probably due to the fluctuating quadrupolar interaction due to stochastic motion of the dilute \elip\ in the glassy matrix.
If the resonance width is quadrupolar, the similarity of $\lambda_s$ and the linewidths is reasonable. In the glass, this motion likely has a distribution of spatial range and energy barrier. The low $T$ peak is absent in the crystal and suggests some fluctuations peculiar to the glass that have a very low barrier.

The origin of the fast component remains unclear. Because of its small fraction (see Appendix), it's rate is less reliable, but there
are clear similarities with the crystal strongly suggesting a common origin.
Like the slow component, $\lambda_f(T)$ exhibits a small broad peak at about the same low temperature.
Its presence in both components, suggest the corresponding process is intrinsic to \ce{SiO2} and not related to \lip\ dynamics.
If the same fluctuations cause both peaks, we must conclude the fast ``site'' is more strongly coupled. This may reflect the distance
to some characteristic defect\footnote{In this context, a defect is anything other than a random configuration of corner-sharing \ce{SiO4} tetrahedra.}
in the \ce{SiO2} matrix with low temperature dynamics.
There are known defects in \ce{SiO2} that could, in principle, account for enhanced relaxation of \elip\ in their vicinity.
Many have been observed by EPR\cite{Griscom2011} (i.e.\ they contain an unpaired electron spin).
This opens up another coupling to nearby nuclear spins through the magnetic field rather than the EFG.
Both experiments and simulations find that non-bridging oxygen defects (an oxygen bound to a single Si atom rather than 2),
are associated with interstitial alkalis\cite{Oviedo1998}.
With some probability, the implanted \elip\ may even produce such a defect to which it may bind.
In the glass, the fast relaxing signal is smaller, suggesting that fewer \elip\ finds its way to such a local defect.
The similarity between the two glasses shows H atoms are not necessary for this defect.
While defects are a likely candidate, it is worth considering that even in their absence,
very low energy structural excitations may occur in \ce{SiO2}. For example, consider a particularly poorly packed region where
\ce{SiO4} tetrahedra have two nearly equal energy ``conformations'' (in the sense of organic chemistry)
with a small barrier between them, so that they remain locally dynamic down to very low temperature and may even
tunnel as $T\rightarrow 0$ K\cite{Szeftel1978}.

\section{Summary}

The NMR of ultradilute implanted \elip\ in vitreous quartz is both similar to and different from that in crystalline \ce{SiO2}.
It is reasonable to find quadrupolar broadened resonances in the glass, but the quantitative similarity with the crystal is a little surprising given the substantial free volume in the glass. Biexponential rather than stretched relaxation is also surprising in the glass pointing to two distinct characteristic ``sites'' for the implanted ion. The large slow relaxing signal shows some similarities with the crystal.
The apparent upward shift in the diffusive peak strongly suggests higher barrier to ionic diffusion in the glass.
The complexity seen around 150 K, tentatively attributed to the occurrence of \elin\ in the crystal\cite{quartz2025},  is absent in both glasses.
There is a broad low temperature peak in $1/T_1$ in both the slow and fast components in both glasses that is absent in the crystal.
This appears to point to some very low energy excitations, perhaps due to a characteristic defect site in the \ce{SiO2} structure.

\section{Appendix}

\begin{figure}[th]
\begin{center}
\includegraphics[width=\columnwidth]{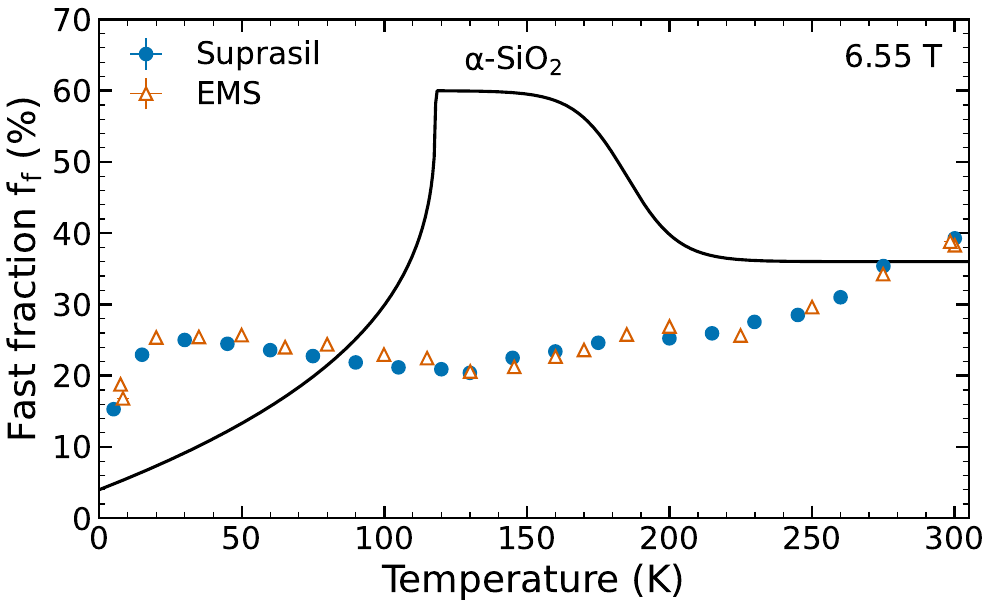}
\caption{
The relative fraction of the small fast relaxing component in the spin-lattice relaxation compared to the crystal (black curve)\cite{quartz2025}.
While the glasses are similar to the crystal at 300 K, they diverge substantially below this, showing none of the features attributed to possible formation of \elin\ around 150 K.
}
\label{fig:ff}
\end{center}
\end{figure}

\paragraph{Biexponential Fraction} Relaxation rates $\lambda_i$ from the fits using \Cref{eqn:biexp} are shown in \Cref{fig:slrrates}.
For completeness here we include the other parameter, the fraction of the fast component $f_f$ shown in \Cref{fig:ff} in comparison with the crystal.
At room temperature, the glasses and crystal are similar, but they exhibit a very different $T$ dependence, diverging rapidly upon cooling,
with the glasses showing a significantly smaller $f_f$ down to $\sim 70$ K.
Below this, $f_f$ is  relatively constant while it continues to decrease in the crystal.

\paragraph{X-ray Characterization}

\begin{figure}[th]
\begin{center}
\includegraphics[width=\columnwidth]{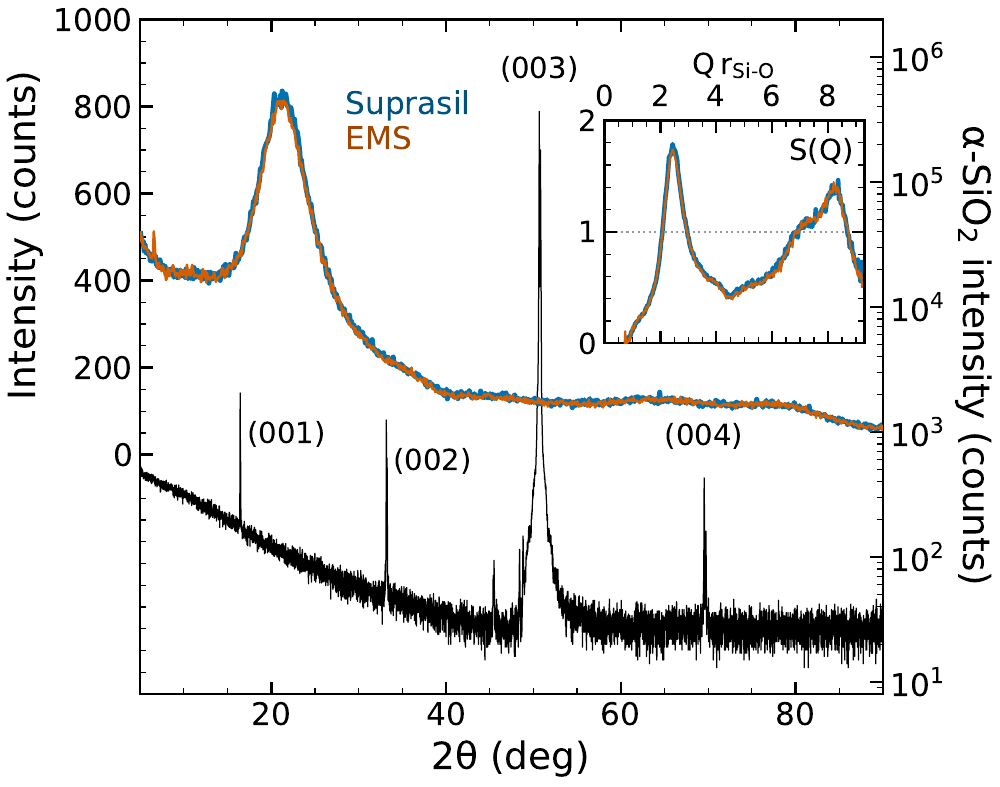}
\caption{
X-ray diffraction measurements showing the main allowed (003) peak from the crystal (black line, left scale) and several smaller higher order peaks in dramatic contrast to the two glasses (coloured lines, right scale) which are quite similar. Inset: The derived X-ray structure factor $S(Q)$ vs.\ the dimensionless $Qr_{Si-O}$, with $r_{Si-O} = 1.60$ \AA, the average Si-O bond length.
}
\label{fig:xrd}
\end{center}
\end{figure}

X-ray diffraction (XRD) was measured in Bragg–Brentano reflection geometry
(Cu $K_\alpha$, $2\theta = 5 - 90^\circ$, $Q \le 5.8$ \AA$^{-1}$) as shown in \Cref{fig:xrd}.
For the crystal, based on the width of the strong nearly resolution-limited (003) diffraction peak
we estimate the coherence length along $c > 300$ nm.

While the information on glass structure from the XRD is rather limited by the Cu $K_\alpha$ radiation, we
converted it to the total static X-ray structure factor $S(Q)$ which is often
used in characterization of glasses~\cite{Cormier2019}. To do this, the crystal data between the diffraction peaks
was used to determine the background, and at high angles, the incoherent amplitude is used for an approximate calibration of the intensity.
This relies on: the samples having the same nominal composition, identical measurement conditions, and
the sample thickness being considerably larger than the X-ray attenuation length.
After small corrections for polarization and geometry at low angles, the
Faber--Ziman structure factor~\cite{Cormier2019} was obtained as
\begin{equation*}
  S(Q) = \frac{\tilde{I}(Q) - \left(\langle f^2\rangle - \langle f\rangle^2\right)}
              {\langle f\rangle^2},
\end{equation*}
where $\tilde{I}(Q)$ is the corrected normalized coherent intensity per atom,
and $\langle f\rangle$, $\langle f^2\rangle$ are compositional averages of the
neutral-atom form factors $f_j(Q)$~\cite{ScattFac2006},
\begin{equation*}
  \langle f^2\rangle = \sum_j c_j f_j^2(Q), \qquad
  \langle f\rangle = \sum_j c_j f_j(Q),
\end{equation*}
with stoichiometric fractions $c_{\mathrm{Si}} = 1/3$, $c_{\mathrm{O}} = 2/3$.
The limited $Q$ range renders the magnitude of $S(Q)$ uncertain by
$\sim$20\%, but the peak positions and the overall shape (inset of \Cref{fig:xrd})
agree well with published $S(Q)$ for vitreous silica~\cite{Meade1992,Kohara2005},
and the two glasses are indistinguishable by this measure.

\section{Acknowledgements}

We are grateful to R.\ Abasalti, D.\ Arseneau, B.\ Hitti, B.\ Smith, and D.\ Vyas for technical assistance.
This work was supported by NSERC Discovery grants and, in part, by funding from the Max Planck-UBC-UTokyo Center
for Quantum Materials and the Canada First Research Excellence Fund, Quantum Materials and Future Technologies Program.
We thank S.\ Vanka for help with the sample preparation, A.E.\ Lam for the XRD, and G.\ Robinson-Leith and R.F.\ Kiefl
for a careful reading of the manuscript.

\bibliography{SiO2,bnmr}

\end{document}